\documentclass[11pt]{article}
\usepackage[margin=1in]{geometry}
\usepackage{amsmath, amssymb, amsthm, mathtools}
\usepackage{hyperref}
\usepackage{enumitem}
\usepackage{array}

\newcommand{\E}{\mathbb{E}}
\newcommand{\agents}{\mathcal{N}}
\newcommand{\items}{\mathcal{M}}

\theoremstyle{plain}
\newtheorem{theorem}{Theorem}[section]
\newtheorem{lemma}{Lemma}[section]
\newtheorem{proposition}{Proposition}[section]
\newtheorem{claim}{Claim}[section]
\newtheorem{corollary}{Corollary}[section]
\theoremstyle{definition}
\newtheorem{definition}{Definition}[section]
\newtheorem{assumption}{Assumption}[section]

\title{Constant-MMS allocations with subadditive valuations}
\author{Uriel Feige\thanks{Weizmann Institute, Israel. uriel.feige@weizmann.ac.il}
\and Assaf Fine\thanks{Weizmann Institute, Israel. assaf.fine@weizmann.ac.il}}
\date{December 2026}

\begin{document}

\maketitle

\begin{abstract}
We consider allocation of indivisible items to $n$ agents with equal entitlements and subadditive valuations. Previous work [Li and Sun, 2026] established the existence of $\Omega(\frac{1}{\log^* n})$-MMS allocations in this setting. We show the existence of $\Omega(1)$-MMS allocations, and more specifically, of $\frac{1}{8}$-MMS allocations and of $\frac{1}{9}$-APS allocations. Our proofs introduce a framework that we refer to as {\em bi-entitlements}. Once this framework is introduced, proofs of various components of it follow quite easily by adapting previously known proof techniques.
\end{abstract}

\section{Introduction}\label{sec:introduction}

We consider the problem of allocating a set $\items$ of $m$ indivisible items (also referred to as goods) to a set $\agents$ of $n$ agents. Every agent $i$ has a \emph{valuation function} (also referred to just as \emph{valuation}, for short) $v_i \colon 2^{\items} \rightarrow \mathbb{R}_{\ge 0}$ that is normalized ($v_i(\emptyset) = 0$) and monotone ($v_i(S) \le v_i(T)$ for every $S \subseteq T \subseteq \items$). For an item $e$, we use $v_i(e)$ as shorthand notation for $v_i(\{e\})$. A valuation $v$ is \emph{subadditive} if $v(S \cup T) \le v(S) + v(T)$ for every two sets $S, T \subseteq \items$. Every agent $i$ has an \emph{entitlement} $b_i > 0$, where $\sum_{i \in \agents} b_i = 1$. In the case of \emph{equal entitlements}, $b_i = \frac{1}{n}$ for every agent $i$. An \emph{allocation} $A = (A_1, \ldots, A_n)$ is a partition of $\items$ into $n$ disjoint subsets (referred to as \emph{bundles}), where agent $i$ receives bundle $A_i$.

We consider two fairness notions. The first, for agents with equal entitlements, is the maximin share of Budish~\cite{Bud11}.

\begin{definition}\label{def:mms}
The \emph{maximin share} (MMS) of an agent is the maximum value that she can secure for herself if she were to partition the set of items into $n$ bundles, and receive the least valuable bundle:
\[
  MMS(\items, v_i, n) = \max_{(P_1, \ldots, P_n)} \; \min_{j \in \{1, \ldots, n\}} v_i(P_j),
\]
where $(P_1, \ldots, P_n)$ ranges over all partitions of $\items$ into $n$ bundles. A partition that attains the maximum is an \emph{MMS partition} of agent $i$, and its bundles are \emph{MMS bundles} of agent $i$.
\end{definition}

The second, for agents with arbitrary entitlements, is the AnyPrice share of Babaioff, Ezra and Feige~\cite{BEF24}.

\begin{definition}\label{def:aps}
The \emph{AnyPrice share} (APS) of an agent with valuation $v$ and entitlement $0 < b \le 1$, denoted by $APS(\items, v, b)$, is the largest value $z$ such that for every choice of nonnegative prices for the items that sum up to~1, there is a bundle of value at least $z$ whose price (the sum of the prices of its items) is at most $b$. If there are no items, then the APS is~0.
\end{definition}

For $0 < \rho \le 1$, an allocation is \emph{$\rho$-APS} if $v_i(A_i) \ge \rho \cdot APS(\items, v_i, b_i)$ for every agent $i$, and it is \emph{$\rho$-MMS} if $v_i(A_i) \ge \rho \cdot MMS(\items, v_i, n)$ for every agent $i$. We say that $\rho$-APS (or $\rho$-MMS) allocations exist if every allocation instance of the type considered has such an allocation. For agents with equal entitlements the APS is at least as large as the MMS~\cite{BEF24}, and so every $\rho$-APS allocation is also $\rho$-MMS.

We also consider \emph{randomized allocations}, which are distributions over allocations. A guarantee holds \emph{ex-post} if it holds for every allocation in the support of the distribution, and \emph{ex-ante} if it holds in expectation. The ex-ante guarantees are with respect to the \emph{maximum expectation share} (MES) of~\cite{BF24, Fei26},
\[
  MES(\items, v_i, n) = \max_{(P_1, \ldots, P_n)} \; \frac{1}{n} \sum_{j=1}^{n} v_i(P_j) ,
\]
which is at least as large as the MMS. A randomized allocation is $\eta$-MES ex-ante if $\E[v_i(A_i)] \ge \eta \cdot MES(\items, v_i, n)$ for every agent $i$.

For subadditive valuations and equal entitlements, there are allocation instances that have no $\rho$-MMS allocation for $\rho > \frac{1}{2}$~\cite{GHSSY22}. The values of $\rho$ for which $\rho$-MMS allocations were shown to exist improved from $\Omega(\frac{1}{\log m})$~\cite{GHSSY22}, through bounds that depend only on $n$~\cite{SS24, FH25, SS25}, to $\Omega(\frac{1}{\log\log n})$~\cite{Fei25}, and recently to $\Omega(\frac{1}{\log^* n})$ by Li and Sun~\cite{LS26}. In our work, we show that there is a constant $\rho > 0$ for which $\rho$-MMS allocations exist. We also show a similar  result with respect to the APS. Moreover, these results hold together with ex-ante guarantees with respect to the MES.

\subsection{Our results}\label{sec:results}

A \emph{multi-allocation} gives every agent $i$ a set $A_i \subseteq \items$, where these sets may intersect. For a positive integer $d$, it is a \emph{$d$-multi-allocation} if every item is a member of at most $d$ of the sets. The notions of $\rho$-APS and $\rho$-MMS extend to multi-allocations without change. Our main result, from which our other results are derived, is the following.

\begin{theorem}\label{thm:main}
For subadditive valuations and agents with arbitrary entitlements, $\frac{1}{3}$-APS $2$-multi-allocations exist.
\end{theorem}

Theorem~\ref{thm:main} has the following immediate implication for agents with equal entitlements.

\begin{corollary}\label{cor:APS}
For subadditive valuations and agents with equal entitlements, one can obtain $\frac{1}{9}$-APS allocations (and hence also $\frac{1}{9}$-MMS allocations) ex-post together with $\frac{1}{19}$-MES ex-ante.
\end{corollary}

 The $\frac{1}{9}$-APS guarantee in Corollary~\ref{cor:APS} implies also a $\frac{1}{9}$-MMS guarantee, because $APS(\items, v_i, \frac{1}{n}) \ge MMS(\items, v_i, n)$. The ex-post guarantees in Corollary~\ref{cor:APS} follow from Theorem~\ref{thm:main} by an application of results of~\cite{Fei25} (see Section~\ref{sec:equal}). The proof there is non-constructive, so we do not know whether these ex-post guarantees can be achieved by a polynomial time algorithm. Given the ex-post guarantees, the simultaneous ex-ante guarantees follow by an application of results of~\cite{Fei26}. This is almost a blackbox application. The results of~\cite{Fei26} are stated for the MMS, but we observe that the proof there applies also to the APS (see Section~\ref{app:exante} in the appendix).

If the APS is replaced by the MMS, then the bounds of Corollary~\ref{cor:APS} can be improved. Here we illustrate one improvement, and we will present additional improvements in a revised version of this manuscript. The improvement is based on the following lemma.

\begin{lemma}\label{lem:MMS}
Let $q \ge 3$ be an integer. For subadditive valuations and agents with equal entitlements, if $\frac{1}{q}$-MMS $2$-multi-allocations exist, then $\frac{1}{3q-1}$-MMS allocations exist.
\end{lemma}

Our proof of Lemma~\ref{lem:MMS}, which appears in Section~\ref{app:mms} in the appendix, uses in an essential way the fact that $q \ge 3$ and that we are concerned with the MMS and not with the APS. Theorem~\ref{thm:main} and Lemma~\ref{lem:MMS} (with $q = 3$), together with~\cite{Fei26}, imply the following corollary.

\begin{corollary}\label{cor:MMS}
For subadditive valuations and agents with equal entitlements, one can obtain $\frac{1}{8}$-MMS allocations ex-post together with $\frac{1}{17}$-MES ex-ante.
\end{corollary}

\subsection{The bi-entitlements proof technique}\label{sec:technique}

Our proof of Theorem~\ref{thm:main} introduces a technique that we refer to as {\em bi-entitlements}. In this technique, we associate with each agent $i$ two entitlements, $b_i$ and $b'_i$. It always holds that $0 < b'_i \le b_i \le 1$. The technique involves two main lemmas, each producing a different allocation. Lemma~\ref{lem:b'_i} provides guarantees that can be given to agents $i$ relative to $APS(\items, v_i, b'_i)$ (as a function also of $b_i$). Lemma~\ref{lem:b_i} provides guarantees that can be given to agents $i$ relative to $APS(\items, v_i, b_i)$ (as a function also of $b'_i$). We now state the two lemmas.

\begin{lemma}\label{lem:b'_i}
Consider a set $\agents$ of agents with subadditive valuations, where with every agent $i$ we associate $0 < b'_i \le b_i \le 1$, with $\sum_{i \in \agents} b_i \le 1$. For each $i$, let $k_i$ be the smallest integer such that $k_i > \frac{b_i}{b'_i}$. Then there is a partition of $\agents$ into two sets $S$ and $R$ such that the following holds.
\begin{itemize}
  \item There is an allocation in which every agent $i \in S$ gets at least $\frac{1}{2} \cdot APS(\items, v_i, b'_i)$.
  \item The set $R$ of remaining agents satisfies $\sum_{i \in R} k_i \cdot b_i \le 1$.
\end{itemize}
\end{lemma}

\begin{lemma}\label{lem:b_i}
Consider a set $R$ of agents with subadditive valuations, where with every agent $i$ we associate $0 < b'_i \le b_i \le 1$, with $\sum_{i \in R} \frac{(b_i)^2}{b'_i} \le 1$. Then there is an allocation in which every agent $i \in R$ gets a bundle of value at least $APS(\items, v_i, b_i) - \max_{0 < b < b'_i} APS(\items, v_i, b)$.
\end{lemma}

The maximum in Lemma~\ref{lem:b_i} is attained, because the APS of agent $i$ is always one of the finitely many values of $v_i$.

Given Lemmas~\ref{lem:b'_i} and~\ref{lem:b_i}, the proof of Theorem~\ref{thm:main} is straightforward.

\begin{proof}[Proof of Theorem~\ref{thm:main}]
Consider an allocation instance with subadditive valuations, where the entitlement of each agent $i \in \agents$ is $b_i > 0$, with $\sum_{i \in \agents} b_i = 1$. We say that a bundle $B \subseteq \items$ is acceptable for agent $i$ if $v_i(B) \ge \frac{1}{3} \cdot APS(\items, v_i, b_i)$. We need to prove the existence of a $2$-multi-allocation that gives every agent an acceptable bundle. For an agent whose APS is~0 the empty bundle is acceptable. We remove these agents, and then $\sum_{i \in \agents} b_i \le 1$.

For each agent $i$, let $b'_i$ be the smallest value such that $APS(\items, v_i, b'_i) \ge \frac{2}{3} \cdot APS(\items, v_i, b_i)$. Necessarily, $0 < b'_i \le b_i$. We note that $b'_i$ is the value of a linear program (based on the definition of the APS by fractional partitions, see Section~\ref{sec:preliminaries}), and hence it is well defined.

We apply Lemma~\ref{lem:b'_i} with these choices of $b_i$ and $b'_i$. This partitions $\agents$ into two sets, $S$ and $R$. For $S$, we have an allocation in which every agent $i \in S$ gets a bundle of value at least $\frac{1}{2} \cdot APS(\items, v_i, b'_i) \ge \frac{1}{3} \cdot APS(\items, v_i, b_i)$. Hence, every agent in $S$ gets an acceptable bundle.

For agents in $R$, the condition $\sum_{i \in R} k_i \cdot b_i \le 1$ holds. As $k_i > \frac{b_i}{b'_i}$, this implies that the condition $\sum_{i \in R} \frac{(b_i)^2}{b'_i} \le 1$ also holds. Thus, we can apply Lemma~\ref{lem:b_i} with the set $R$ of agents and the set $\items$ of items. This gives an allocation in which every agent $i \in R$ gets a bundle of value at least $APS(\items, v_i, b_i) - \max_{0 < b < b'_i} APS(\items, v_i, b)$. By the minimality of $b'_i$, we have that $\max_{0 < b < b'_i} APS(\items, v_i, b) < \frac{2}{3} \cdot APS(\items, v_i, b_i)$. Thus, every agent in $R$ gets an acceptable bundle.

Finally, we combine the two allocations, the one for $S$ and the one for $R$, into one multi-allocation. As every item is allocated to at most one agent in $S$ and to at most one agent in $R$, this is a $2$-multi-allocation. As every agent is either in $S$ or in $R$, and in either case gets an acceptable bundle, this proves Theorem~\ref{thm:main}.
\end{proof}

It remains to prove Lemmas~\ref{lem:b'_i} and~\ref{lem:b_i}. Their proofs are presented in Section~\ref{sec:proofs}. Here we explain the relevance of previously known proof techniques to these lemmas.

Lemma~\ref{lem:b'_i} is proved by a probabilistic method. We prove an auxiliary lemma (Lemma~\ref{lem:aux}), stating that there is a randomized allocation that gives each agent $i$ probability at least $1 - \frac{1}{k_i}$ to get a bundle of value at least $\frac{1}{2} \cdot APS(\items, v_i, b'_i)$. The auxiliary lemma easily implies Lemma~\ref{lem:b'_i}.

Previously known results already proved special cases of the auxiliary lemma. To see the connection to previous results, observe that in Lemma~\ref{lem:b'_i}, the inequality $k_i > \frac{b_i}{b'_i}$ is strict. So, if $\frac{b_i}{b'_i}$ is an integer, then $k_i = \frac{b_i}{b'_i} + 1$. One line of work proved special cases of the auxiliary lemma through a {\em guiding graph} technique. This technique was introduced in~\cite{Fei09}, and the results there correspond to the case that $\sum_i b'_i = 1$ (which implies that $b_i = b'_i$ and $k_i = 2$). The guiding graph technique was further extended in~\cite{SS25}, and the results there correspond to the case in which the $b_i$ are equal, and for an integer $q \ge 2$, for all $i$ we have $b_i = q \cdot b'_i$ (implying that $k_i = q + 1$).

A different line of work uses a technique in which agents place bids on the items, and the bids that an agent faces are compared with independent draws from the same distribution. Such a comparison appears in~\cite{FFGL13}, in the analysis of equilibria of simultaneous auctions, and in~\cite{BCGL17}. MacRury et al.~\cite{MNP26} (Lemma~B.1 there) use it in order to give a different proof for the case in which the $b_i$ are equal and $b_i = q \cdot b'_i$ for all $i$, where $q \ge 1$ is an integer. Li and Sun~\cite{LS26} (Lemma~3.1 there), adapting an argument of~\cite{NPS24, NPS25}, use the minimax theorem in order to obtain the distribution over the bids of an agent.

Our auxiliary lemma extends these earlier special cases to a setting in which different agents may have different entitlements and different $k_i$. The known proofs for the special cases can easily be adapted to prove this more general case. In Section~\ref{sec:proofs} we do so for the {bidding} based approach. In Appendix~\ref{sec:guiding} we sketch how this is done for the guiding graph {based} approach.

The proof of Lemma~\ref{lem:b_i} is by showing that an allocation that maximizes a certain potential function satisfies the lemma. In this allocation, every agent $i$ holds some bundle from her $APS(\items, v_i, b_i)$ fractional partition, and those items that are in contention (appear in more than one bundle) are given to one of the contesting agents and deleted from the other bundles. A similar approach was used in~\cite{GHSSY22} for XOS valuations (see also~\cite{FG25}). There, the potential function was some natural lower bound on the welfare of the allocation (the sum of values received by the agents), provided by additive valuations that support the XOS valuations. For subadditive valuations, such a lower bound does not apply. So instead, our potential function provides an estimate (formally, this is neither a lower bound nor an upper bound) for the value lost by agents due to deletions. This estimate is expressed in terms of prices, derived from the price-based definition of $APS(\items, v_i, b'_i)$. Using prices to estimate losses is also done in~\cite{LS26}.

\subsection{Additional related work}\label{sec:related}

Prominent classes of valuations, in increasing order of generality, are additive, submodular, XOS and subadditive valuations. Table~\ref{tab:MMS} presents, for each of these classes, the best lower bound and the best upper bound that are known on the values of $\rho$ for which $\rho$-MMS allocations exist.

\begin{table}[hbt!]
\centering
\begin{tabular}{ | m{4 cm} || m{4 cm} | m{4 cm} | }
 \hline
 \multicolumn{3}{|c|}{Feasible $\rho$ for $\rho$-MMS} \\
 \hline
  & lower bound & upper bound \\
 \hline
 \hline
 Additive \newline valuations & $\frac{7}{9}$ \; \; \cite{HZ25} & $\frac{20}{21}$ \; \; \cite{EG26} \\
 \hline
 Submodular \newline valuations & $\frac{10}{27}$ \; \; \cite{BUF23} & $\frac{2}{3}$ \; \; \cite{KKM23} \\
 \hline
 XOS \newline valuations & $\frac{5}{16}$ \; \; \cite{LS26} & $\frac{1}{2}$ \; \; \cite{GHSSY22} \\
 \hline
 Subadditive \newline valuations & $\frac{1}{8}$ \; \; Corollary~\ref{cor:MMS} & $\frac{1}{2}$ \; \; \cite{GHSSY22} \\
 \hline
\end{tabular}
\caption{Known lower and upper bounds on $\rho$ for the existence of $\rho$-MMS allocations. A lower bound of $\rho$ means that every allocation instance with valuations from the class has a $\rho$-MMS allocation. An upper bound of $\rho$ means that there is an allocation instance with valuations from the class that has no $\rho'$-MMS allocation for $\rho' > \rho$.}
\label{tab:MMS}
\end{table}

For additive valuations, the upper bound in Table~\ref{tab:MMS} is due to an allocation instance with four agents~\cite{EG26}. As the number of agents grows, the fraction of the MMS that can be guaranteed tends to~1: Feige and Grinberg~\cite{FG26b}, and independently Lin, Liu, Tao, Wu and Zhang~\cite{LLT26}, showed that for every $\rho < 1$ there is some $n_{\rho}$ such that every allocation instance with additive valuations and $n \ge n_{\rho}$ agents has a $\rho$-MMS allocation.

For subadditive valuations, better bounds than that of Corollary~\ref{cor:MMS} are known when the number of agents is small: $\frac{1}{2}$-MMS allocations exist when $n \le 4$~\cite{CCMS25}, and $\frac{1}{6}$-MMS allocations exist when $n \le 8$~\cite{Fei25}. For agents with arbitrary entitlements and subadditive valuations, there are allocations that give every agent a $(1 - o(1)) \frac{\log\log m}{\log m}$ fraction of her APS~\cite{FG25}.

For equal entitlements, it was shown in~\cite{SS25} that $\frac{1}{2}$-MMS $d$-multi-allocations exist for $d = O(\log\log n)$, and in~\cite{LS26} that they exist for $d = 1 + \log^* n$. In Theorem~\ref{thm:main} the value of $d$ is~2, but the fraction of the share is $\frac{1}{3}$ and not $\frac{1}{2}$.

\section{Preliminaries}\label{sec:preliminaries}

For nonnegative prices $p(e)$ for the items and a bundle $B$, let $p(B) = \sum_{e \in B} p(e)$. The APS has a second definition, which is based on fractional partitions, and the two definitions are equivalent.

\begin{proposition}[\cite{BEF24}]\label{pro:aps}
Consider an agent with a valuation $v$ over $\items$ and with entitlement $0 < b \le 1$, and let $z \ge 0$. Then $APS(\items, v, b) \ge z$ if and only if there is a distribution over bundles of value at least $z$, such that a bundle $B$ that is drawn from it satisfies $Pr[e \in B] \le b$ for every item $e \in \items$.
\end{proposition}

For a given $0 < z \le v(\items)$, the smallest $b$ for which there is a distribution as in Proposition~\ref{pro:aps} is the value of a linear program, whose variables are $b$ and the probabilities of the bundles of value at least $z$. In every such distribution the bundles are nonempty, and so
\begin{equation}\label{eq:nonempty}
  1 \le \E[|B|] = \sum_{e \in \items} Pr[e \in B] \le m \cdot b .
\end{equation}
In particular, if $APS(\items, v, b) > 0$ then $b \ge \frac{1}{m}$. By either one of the two definitions, the APS is nondecreasing in the entitlement.

For agents with equal entitlements, giving an item to an agent and removing both the item and the agent {decreases} neither the MMS value nor the APS value of any other agent (with respect to the remaining set of items and remaining number of agents).

\begin{lemma}[See for example Claim~11 of~\cite{BUF23}]\label{lem:remove}
Let $n \ge 2$, let $v$ be a valuation over $\items$, and let $e \in \items$. Then
\[
  APS\Bigl(\items \setminus \{e\}, v, \frac{1}{n-1}\Bigr) \ge APS\Bigl(\items, v, \frac{1}{n}\Bigr) \qquad \text{and} \qquad MMS(\items \setminus \{e\}, v, n - 1) \ge MMS(\items, v, n) .
\]
\end{lemma}

\section{Proofs}\label{sec:proofs}

In the proofs we construct disjoint sets $A_i$, one for every agent $i$, that need not contain all items. As valuations are monotone, this suffices, because the remaining items can be allocated arbitrarily.

\subsection{Proof of Lemma~\ref{lem:b'_i}}\label{sec:first}

Lemma~\ref{lem:b'_i} follows from the following auxiliary lemma, which we prove first. {Our proof of the auxiliary lemma compares bids as in~\cite{MNP26} (Claims~\ref{cl:fixed} and~\ref{cl:response}), and uses the minimax theorem as in~\cite{LS26} (Claim~\ref{cl:strategy}).}

\begin{lemma}\label{lem:aux}
Let $\agents$, $b_i$, $b'_i$ and $k_i$ be as in Lemma~\ref{lem:b'_i}. Then there is a randomized allocation $(A_i)_{i \in \agents}$ such that $Pr[v_i(A_i) \ge \frac{1}{2} \cdot APS(\items, v_i, b'_i)] \ge 1 - \frac{1}{k_i}$ for every agent $i$.
\end{lemma}

An agent $i$ with $APS(\items, v_i, b'_i) = 0$ may be given the empty bundle and removed. Hence we assume that $APS(\items, v_i, b'_i) > 0$ for every agent $i$. By Proposition~\ref{pro:aps}, there is a distribution $D'_i$ over bundles $B$ with $v_i(B) \ge APS(\items, v_i, b'_i)$, such that $Pr_{B \sim D'_i}[e \in B] \le b'_i$ for every item $e \in \items$. By~\eqref{eq:nonempty}, $m \cdot b_i \ge m \cdot b'_i \ge 1$.

The sets $A_i$ are determined by bids. A \emph{bid vector} is a function $x : \items \to \{0, 1, 2, \ldots\}$. If every agent $j$ bids $x_j$, then agent $i$ gets the set $\{e \in \items : x_i(e) > \max_{j \ne i} x_j(e)\}$. We first consider a fixed bundle $B$, and an agent $i$ that can draw independent copies of the bids that she faces. Note that $k_i \ge 2$, because $b_i \ge b'_i$.

\begin{claim}\label{cl:fixed}
Let $i$ be an agent, let $B$ be a bundle, and let $y^0, y^1, \ldots, y^{k_i - 1}$ be independent and identically distributed random bid vectors. Suppose that agent $i$ bids $1 + \max_{r \ge 1} y^r(e)$ on every item $e \in B$, and gets the set $G = \{e \in B : 1 + \max_{r \ge 1} y^r(e) > y^0(e)\}$. Then $Pr[v_i(G) \ge \frac{1}{2} \cdot v_i(B)] \ge 1 - \frac{1}{k_i}$.
\end{claim}

\begin{proof}
For $0 \le r \le k_i - 1$, let $B_r = \{e \in B : y^r(e) \le \max_{r' \ne r} y^{r'}(e)\}$ be the set of items of $B$ on which $y^r$ is not the strictly highest bid. As bids are integers, $G = B_0$. Every item $e \in B$ is missing from at most one bundle $B_r$, because $y^r(e) > \max_{r' \ne r} y^{r'}(e)$ holds for at most one index $r$. Hence $B_r \cup B_{r'} = B$ for all $r \ne r'$, and by subadditivity $v_i(B_r) + v_i(B_{r'}) \ge v_i(B)$. Consequently, $v_i(B_r) < \frac{1}{2} \cdot v_i(B)$ holds for at most one index $r$. As $y^0, \ldots, y^{k_i - 1}$ are independent and identically distributed, $p = Pr[v_i(B_r) < \frac{1}{2} \cdot v_i(B)]$ does not depend on $r$, and so $k_i \cdot p = \E\bigl[|\{r : v_i(B_r) < \frac{1}{2} \cdot v_i(B)\}|\bigr] \le 1$. Hence $Pr[v_i(G) < \frac{1}{2} \cdot v_i(B)] = p \le \frac{1}{k_i}$.
\end{proof}

We next consider bids that are drawn from a distribution $\sigma$ that agent $i$ knows. If $\E[x_j(e)] \le m \cdot b_j$ for every agent $j$ and item $e$, then $\E[\max_{j \ne i} x_j(e)] \le \sum_{j \ne i} \E[x_j(e)] \le m \cdot \sum_{j \ne i} b_j \le m \cdot (1 - b_i)$. Hence we consider distributions $\sigma$ with $\E_{y \sim \sigma}[y(e)] \le m \cdot (1 - b_i)$, and bids $x$ of agent $i$ with $\E[x(e)] \le m \cdot b_i$.

\begin{claim}\label{cl:response}
Let $i$ be an agent, and let $\sigma$ be a distribution over bid vectors $y$ with $\E[y(e)] \le m \cdot (1 - b_i)$ for every item $e$. Agent $i$ draws a bundle $B$ from $D'_i$ and bid vectors $y^1, \ldots, y^{k_i - 1}$ from $\sigma$, all independently, and bids $x(e) = 1 + \max_{r \ge 1} y^r(e)$ if $e \in B$, and $x(e) = 0$ if $e \not\in B$. Then $\E[x(e)] \le m \cdot b_i$ for every item $e$. Moreover, if $y$ is drawn from $\sigma$ independently of $x$, then $Pr\bigl[v_i(\{e \in \items : x(e) > y(e)\}) \ge \frac{1}{2} \cdot APS(\items, v_i, b'_i)\bigr] \ge 1 - \frac{1}{k_i}$.
\end{claim}

\begin{proof}
As $(k_i - 1) \cdot b'_i \le b_i$, and as $b'_i \le b_i \le m \cdot (b_i)^2$, every item $e$ satisfies
\[
  \E[x(e)] \le Pr[e \in B] \cdot \Bigl(1 + \sum_{r = 1}^{k_i - 1} \E[y^r(e)]\Bigr) \le b'_i \cdot \bigl(1 + (k_i - 1) \cdot m \cdot (1 - b_i)\bigr) \le b'_i + m \cdot b_i \cdot (1 - b_i) \le m \cdot b_i .
\]
For the second part, condition on $B$ and apply Claim~\ref{cl:fixed} with $y^0 = y$. As $x(e) = 0$ for $e \not\in B$, the set $G$ of Claim~\ref{cl:fixed} is $G = \{e \in \items : x(e) > y(e)\}$, and $Pr[v_i(G) \ge \frac{1}{2} \cdot v_i(B)] \ge 1 - \frac{1}{k_i}$, where $v_i(B) \ge APS(\items, v_i, b'_i)$.
\end{proof}

The bids of Claim~\ref{cl:response} depend on $\sigma$. The following claim gives agent $i$ one distribution $\pi_i$ over bid vectors that she can use against every random bid vector $y$ with $\E[y(e)] \le m \cdot (1 - b_i)$, up to an additive error of $\frac{m^2}{L}$ in the success probability.

\begin{claim}\label{cl:strategy}
For every agent $i$ and every positive integer $L$ there is a distribution $\pi_i$ over bid vectors $x$, with $\E[x(e)] \le m \cdot b_i$ for every item $e$, such that the following holds. Let $x$ be drawn from $\pi_i$, and let $y$ be a random bid vector that is independent of $x$ and satisfies $\E[y(e)] \le m \cdot (1 - b_i)$ for every item $e$. Then $Pr\bigl[v_i(\{e \in \items : x(e) > y(e)\}) \ge \frac{1}{2} \cdot APS(\items, v_i, b'_i)\bigr] \ge 1 - \frac{1}{k_i} - \frac{m^2}{L}$.
\end{claim}

\begin{proof}
Consider a zero sum game in which the row player selects a bid vector $x \in \{0, 1, \ldots, L\}^{\items}$, and the column player selects a bid vector $y \in \{0, 1, \ldots, L - 1\}^{\items}$. The row player pays $\phi(x, y)$ to the column player, where $\phi(x, y) = 1$ if $v_i(\{e \in \items : x(e) > y(e)\}) < \frac{1}{2} \cdot APS(\items, v_i, b'_i)$, and $\phi(x, y) = 0$ otherwise. Let $\mathcal{B}$ be the set of mixed strategies $\pi$ of the row player, and $\mathcal{C}$ the set of mixed strategies $\sigma$ of the column player, such that for every item $e$,
\[
  \sum_{x} \pi(x) \cdot x(e) \le m \cdot b_i \qquad \text{and} \qquad \sum_{y} \sigma(y) \cdot y(e) \le m \cdot (1 - b_i) ,
\]
where the sums are over all of $\{0, 1, \ldots, L\}^{\items}$ and $\{0, 1, \ldots, L - 1\}^{\items}$, respectively. The expected payment is
\[
  F(\pi, \sigma) = \sum_{x} \sum_{y} \pi(x) \cdot \sigma(y) \cdot \phi(x, y) .
\]
Each of the two players has finitely many pure strategies. The sets $\mathcal{B}$ and $\mathcal{C}$ are convex and closed, as they are defined by linear inequalities, none of which is strict. They are not empty, as both contain the mixed strategy that selects the all~0 bid vector with probability~1. Hence by the minimax theorem~\cite{vN28, vN37},
\[
  \min_{\pi \in \mathcal{B}} \; \max_{\sigma \in \mathcal{C}} F(\pi, \sigma) = \max_{\sigma \in \mathcal{C}} \; \min_{\pi \in \mathcal{B}} F(\pi, \sigma) .
\]
By Claim~\ref{cl:response}, whose bids are at most $1 + (L - 1) = L$, every $\sigma \in \mathcal{C}$ satisfies $\min_{\pi \in \mathcal{B}} F(\pi, \sigma) \le \frac{1}{k_i}$. Let $\pi_i \in \mathcal{B}$ attain the minimum on the left hand side. Then $\max_{\sigma \in \mathcal{C}} F(\pi_i, \sigma) \le \frac{1}{k_i}$.

Now let $y$ be as in the claim, and let $y'(e) = \min[y(e), L - 1]$ for every item $e$. The distribution of $y'$ is a mixed strategy $\sigma' \in \mathcal{C}$, as $y' \le y$. By Markov's inequality and a union bound,
\[
  Pr[y' \ne y] \le \sum_{e \in \items} Pr[y(e) \ge L] \le \sum_{e \in \items} \frac{\E[y(e)]}{L} \le \frac{m^2}{L} .
\]
As $x$ is independent of $y'$,
\[
  Pr\Bigl[v_i(\{e \in \items : x(e) > y(e)\}) < \tfrac{1}{2} \cdot APS(\items, v_i, b'_i)\Bigr] \le F(\pi_i, \sigma') + Pr[y' \ne y] \le \frac{1}{k_i} + \frac{m^2}{L} .
\]
\end{proof}

We now prove Lemma~\ref{lem:aux}, and then Lemma~\ref{lem:b'_i}.

\begin{proof}[Proof of Lemma~\ref{lem:aux}]
Let $L$ be a positive integer. Every agent $i$ draws a bid vector $x_i$ from the distribution $\pi_i$ of Claim~\ref{cl:strategy}, independently of the other agents. Let $y_i(e) = \max_{j \ne i} x_j(e)$ for every item $e$ (the maximum over no agents is~0), and let $A_i = \{e \in \items : x_i(e) > y_i(e)\}$. The sets $A_i$ are disjoint. For every agent $i$, the bid vector $y_i$ is independent of $x_i$, and
\[
  \E[y_i(e)] \le \sum_{j \ne i} \E[x_j(e)] \le m \cdot \sum_{j \ne i} b_j \le m \cdot (1 - b_i)
\]
for every item $e$. By Claim~\ref{cl:strategy}, $Pr[v_i(A_i) \ge \frac{1}{2} \cdot APS(\items, v_i, b'_i)] \ge 1 - \frac{1}{k_i} - \frac{m^2}{L}$ for every agent $i$. There are finitely many allocations, and so the distributions over them form a compact set. Hence as $L$ grows, some subsequence of these randomized allocations converges to a randomized allocation in which this probability is at least $1 - \frac{1}{k_i}$ for every agent $i$.
\end{proof}

\begin{proof}[Proof of Lemma~\ref{lem:b'_i}]
Draw an allocation from the randomized allocation of Lemma~\ref{lem:aux}. Let $S = \{i \in \agents : v_i(A_i) \ge \frac{1}{2} \cdot APS(\items, v_i, b'_i)\}$ and $R = \agents \setminus S$. By Lemma~\ref{lem:aux}, $Pr[i \in R] \le \frac{1}{k_i}$ for every agent $i$. Then
\[
  \E\Bigl[\sum_{i \in R} k_i \cdot b_i\Bigr] = \sum_{i \in \agents} k_i \cdot b_i \cdot Pr[i \in R] \le \sum_{i \in \agents} b_i \le 1 .
\]
Hence there is an allocation in the support for which $\sum_{i \in R} k_i \cdot b_i \le 1$.
\end{proof}

\subsection{Proof of Lemma~\ref{lem:b_i}}\label{sec:second}

An agent $i$ for which $APS(\items, v_i, b_i) = \max_{0 < b < b'_i} APS(\items, v_i, b)$ may be given the empty bundle and removed.  Hence, we assume that for every agent $i \in R$,
\begin{equation}\label{eq:gap}
  APS(\items, v_i, b_i) > \max_{0 < b < b'_i} APS(\items, v_i, b) .
\end{equation}
By Proposition~\ref{pro:aps}, there is a distribution $D_i$ over bundles of value at least $APS(\items, v_i, b_i)$, such that a bundle $B$ that is drawn from $D_i$ satisfies $Pr[e \in B] \le b_i$ for every item $e$. We refer to the bundles in the support of $D_i$ as the \emph{APS bundles} of agent $i$.

\begin{claim}\label{cl:prices}
For every agent $i \in R$ there are nonnegative prices $p_i(e)$ for the items, with $p_i(\items) = \frac{1}{b'_i}$, such that every bundle $T$ with $p_i(T) < 1$ satisfies $v_i(T) \le \max_{0 < b < b'_i} APS(\items, v_i, b)$. In particular, $p_i(B) \ge 1$ for every APS bundle $B$ of agent $i$.
\end{claim}

\begin{proof}
Let $b^1, b^2, \ldots$ be positive numbers smaller than $b'_i$ that tend to $b'_i$. By Definition~\ref{def:aps}, and as $v_i$ has finitely many values, for every $t$ there are nonnegative prices $q^t$ with $q^t(\items) = 1$ such that every bundle of price at most $b^t$ has value at most $APS(\items, v_i, b^t)$. Hence $q^t(T) > b^t$ for every bundle $T$ with $v_i(T) > \max_{0 < b < b'_i} APS(\items, v_i, b)$. The nonnegative prices that sum up to~1 form a compact set, and so some subsequence of $q^1, q^2, \ldots$ converges to prices $q$ with $q(\items) = 1$, and $q(T) \ge b'_i$ for every such bundle $T$. The prices $p_i(e) = \frac{q(e)}{b'_i}$ are as desired. The last part of the claim holds by~\eqref{eq:gap}.
\end{proof}

For every agent $i \in R$, fix prices $p_i$ as in Claim~\ref{cl:prices}. The following definition and claim use only two properties of these prices: that $p_i(\items) = \frac{1}{b'_i}$, and that $p_i(B) \ge 1$ for every APS bundle $B$ of agent $i$.

\begin{definition}\label{def:selection}
A \emph{selection} consists of an APS bundle $B_i$ of agent $i$ and a set $A_i \subseteq B_i$, for every agent $i \in R$, such that the sets $A_i$ are disjoint. The \emph{potential} of an agent $i \in R$ in the selection is $\Phi_i$, and the \emph{potential} of the selection is $\Phi$, where
\begin{equation}\label{eq:potential}
  \Phi_i = \frac{(b_i)^2}{b'_i} \cdot \frac{1 - p_i(B_i \setminus A_i)}{p_i(B_i)} \qquad \text{and} \qquad \Phi = \sum_{i \in R} \Phi_i .
\end{equation}

\end{definition}

There are finitely many selections (the support of every $D_i$ is finite), and there is at least one, with $A_i = \emptyset$ for every agent $i \in R$. We choose a selection of maximum potential, and show that its sets $A_i$ are as required in Lemma~\ref{lem:b_i}. The main step is the following claim.

\begin{claim}\label{cl:exchange}
In a selection of maximum potential, $p_i(B_i \setminus A_i) < 1$ for every agent $i \in R$.
\end{claim}

\begin{proof}
Consider a selection of maximum potential, let $\Phi$ denote its potential, and suppose for the sake of contradiction that $p_i(B_i \setminus A_i) \ge 1$ for some agent $i \in R$. Consider the following \emph{random update} of the selection: draw a bundle $B$ from $D_i$, replace both $B_i$ and $A_i$ by $B$, and replace $A_j$ by $A_j \setminus B$ for every other agent $j \in R$. This gives a selection. We show that its potential $\Phi'$ satisfies
\[
  \E[\Phi'] \ge \Phi + b_i \cdot \Bigl(1 - \sum_{j \in R \setminus \{i\}} \frac{(b_j)^2}{b'_j}\Bigr) .
\]

Before the update, the potential $\Phi_i$ of agent $i$ in~\eqref{eq:potential} is at most~0. After the update it is $\frac{(b_i)^2}{b'_i} \cdot \frac{1}{p_i(B)}$. As every item is in $B$ with probability at most $b_i$, we have that $\E[p_i(B)] \le b_i \cdot p_i(\items) = \frac{b_i}{b'_i}$. By convexity of the function $\frac{1}{x}$ for $x > 0$, we have that $\E[\frac{1}{p_i(B)}] \ge \frac{1}{\E[p_i(B)]} \ge \frac{b'_i}{b_i}$. Hence $\Phi_i$ increases in expectation by at least $b_i$.

Consider now an agent $j \in R \setminus \{i\}$. Her set loses the items of $A_j \cap B$, and $\E[p_j(A_j \cap B)] \le b_i \cdot p_j(A_j) \le b_i \cdot p_j(B_j)$. Hence the potential $\Phi_j$ of agent $j$ decreases in expectation by at most $b_i \cdot \frac{(b_j)^2}{b'_j}$. As $\Phi = \sum_{j \in R} \Phi_j$, the inequality above follows by linearity of expectation.

As $\sum_{j \in R} \frac{(b_j)^2}{b'_j} \le 1$ and $\frac{(b_i)^2}{b'_i} > 0$, it follows that $\E[\Phi'] > \Phi$. Hence some outcome of the random update is a selection of potential larger than $\Phi$, contradicting the maximality of $\Phi$.
\end{proof}

\begin{proof}[Proof of Lemma~\ref{lem:b_i}]
 Consider a selection of maximum potential. By Claim~\ref{cl:exchange}, $p_i(B_i \setminus A_i) < 1$ for every agent $i \in R$, and by Claim~\ref{cl:prices} and subadditivity,
\[
  v_i(A_i) \ge v_i(B_i) - v_i(B_i \setminus A_i) \ge APS(\items, v_i, b_i) - \max_{0 < b < b'_i} APS(\items, v_i, b) . \qedhere
\]
\end{proof}

\subsection{Agents with equal entitlements}\label{sec:equal}

Here we prove the ex-post guarantees of Corollary~\ref{cor:APS}. For the MMS, the \emph{subadditive MMS sampling lemma} (Lemma~3 of~\cite{Fei25}) already shows that if $\rho$-MMS $2$-multi-allocations exist, then $\frac{\rho}{3}$-MMS allocations exist, and so Theorem~\ref{thm:main} implies the existence of $\frac{1}{9}$-MMS allocations. Here we need the corresponding statement for the APS. We use the following lemma, which is the case $d = 2$ of Theorem~1 of~\cite{Fei25}.

\begin{lemma}[\cite{Fei25}]\label{lem:halving}
Let $A_1, \ldots, A_n$ be a $2$-multi-allocation, and suppose that the valuations of the agents are subadditive. Then there are disjoint sets of items $A'_1, \ldots, A'_n$ such that every agent $i$ satisfies $A'_i \subseteq A_i$ and
\[
  v_i(A'_i) \ge \frac{1}{2} \cdot \Bigl(v_i(A_i) - \max_{e \in A_i} v_i(e)\Bigr)
\]
(for an agent $i$ with $A_i = \emptyset$, the maximum is taken to be~0).
\end{lemma}

\begin{proof}[Proof of the ex-post guarantees of Corollary~\ref{cor:APS}]
As long as there are an agent $i$ and an item $e$ that were not yet removed, with $v_i(e) \ge \frac{1}{9} \cdot APS(\items, v_i, \frac{1}{n})$, item $e$ is given to agent $i$, and both of them are removed. Let $\items'$ denote the set of items that remain, and let $n'$ denote the number of agents that remain. If $n' = 0$ we are done. Otherwise, by Lemma~\ref{lem:remove}, $APS(\items', v_i, \frac{1}{n'}) \ge APS(\items, v_i, \frac{1}{n})$ for every remaining agent $i$. By Theorem~\ref{thm:main}, there is a $2$-multi-allocation of $\items'$ that gives every remaining agent $i$ a set $A_i$ with $v_i(A_i) \ge \frac{1}{3} \cdot APS(\items, v_i, \frac{1}{n})$. As $v_i(e) < \frac{1}{9} \cdot APS(\items, v_i, \frac{1}{n})$ for every item $e \in \items'$, Lemma~\ref{lem:halving} gives the remaining agents disjoint sets $A'_i \subseteq A_i$ with
\[
  v_i(A'_i) \ge \frac{1}{2} \cdot \Bigl(\frac{1}{3} - \frac{1}{9}\Bigr) \cdot APS\Bigl(\items, v_i, \frac{1}{n}\Bigr) = \frac{1}{9} \cdot APS\Bigl(\items, v_i, \frac{1}{n}\Bigr) . \qedhere
\]
\end{proof}

\section{Discussion}\label{sec:discussion}

For agents with equal entitlements and subadditive valuations, there is a large gap between the lower bound of $\frac{1}{8}$ of Corollary~\ref{cor:MMS} and the upper bound of $\frac{1}{2}$ of~\cite{GHSSY22} on the fraction of the MMS that can be guaranteed. We do not know what the best possible fraction is. By Corollary~\ref{cor:reciprocal} (see Section~\ref{sec:best} in the appendix), it is $\frac{1}{k}$ for some integer $2 \le k \le 8$, namely, it is one of the seven values $\frac{1}{2}, \frac{1}{3}, \ldots, \frac{1}{8}$. We have preliminary results suggesting that the lower bound of $\frac{1}{8}$ can be improved. Is $k = 2$?

For agents with arbitrary entitlements, we do not know whether there is a constant $\rho > 0$ for which $\rho$-APS allocations exist. The proof of Corollary~\ref{cor:APS} does not extend to this setting. As Lemma~\ref{lem:halving} may lose the value of one item, the proof first removes agents together with single items of large value, and when entitlements are not equal, this may decrease the APS of the remaining agents.

\subsection*{Acknowledgements}

The proofs in this paper were developed through extensive interaction with AI tools (GPT 6.2 Astra and GPT 6.3 Astra of OpenAI, and Claude Fable 5.2 and Claude Opus 5.5 of Anthropic). These tools also assisted in preparing the manuscript. The authors assume full responsibility for the results in this paper.

\bibliographystyle{alpha}
\bibliography{references}

@article{BCGL17,
  author       = {Xiaohui Bei and
                  Ning Chen and
                  Nick Gravin and
                  Pinyan Lu},
  title        = {Worst-Case Mechanism Design via {B}ayesian Analysis},
  journal      = {{SIAM} J. Comput.},
  volume       = {46},
  number       = {4},
  pages        = {1428--1448},
  year         = {2017},
  doi          = {10.1137/16M1067275}
}

@article{BEF24,
  author       = {Moshe Babaioff and
                  Tomer Ezra and
                  Uriel Feige},
  title        = {Fair-Share Allocations for Agents with Arbitrary Entitlements},
  journal      = {Math. Oper. Res.},
  volume       = {49},
  number       = {4},
  pages        = {2180--2211},
  year         = {2024},
  doi          = {10.1287/MOOR.2021.0199}
}

@article{BF24,
  author       = {Moshe Babaioff and
                  Uriel Feige},
  title        = {Share-Based Fairness for Arbitrary Entitlements},
  journal      = {CoRR},
  volume       = {abs/2405.14575},
  year         = {2024},
  doi          = {10.48550/ARXIV.2405.14575}
}

@article{Bud11,
  author       = {Eric Budish},
  title        = {The Combinatorial Assignment Problem: Approximate Competitive Equilibrium from Equal Incomes},
  journal      = {J. Polit. Econ.},
  volume       = {119},
  number       = {6},
  pages        = {1061--1103},
  year         = {2011},
  doi          = {10.1086/664613}
}

@article{BUF23,
  author       = {Ben Uziahu, Gilad and
                  Uriel Feige},
  title        = {On Fair Allocation of Indivisible Goods to Submodular Agents},
  journal      = {CoRR},
  volume       = {abs/2303.12444},
  year         = {2023},
  doi          = {10.48550/ARXIV.2303.12444}
}

@inproceedings{CCMS25,
  author       = {George Christodoulou and
                  Vasilis Christoforidis and
                  Symeon Mastrakoulis and
                  Alkmini Sgouritsa},
  title        = {Maximin Share Guarantees for Few Agents with Subadditive Valuations},
  booktitle    = {{IJCAI}},
  pages        = {3788--3795},
  publisher    = {ijcai.org},
  year         = {2025},
  note         = {Full version: arXiv:2502.05141},
  doi          = {10.24963/IJCAI.2025/421}
}

@article{EG26,
  author       = {Tomer Ezra and
                  Tamar Garbuz},
  title        = {Improved Impossibility Bounds for Maximin Share Allocations},
  journal      = {CoRR},
  volume       = {abs/2609.15085},
  year         = {2026},
  doi          = {10.48550/ARXIV.2609.15085}
}

@article{Fei09,
  author       = {Uriel Feige},
  title        = {On Maximizing Welfare When Utility Functions Are Subadditive},
  journal      = {{SIAM} J. Comput.},
  volume       = {39},
  number       = {1},
  pages        = {122--142},
  year         = {2009},
  doi          = {10.1137/070680977}
}

@article{Fei25,
  author       = {Uriel Feige},
  title        = {From multi-allocations to allocations, with subadditive valuations},
  journal      = {CoRR},
  volume       = {abs/2506.21493},
  year         = {2025},
  doi          = {10.48550/ARXIV.2506.21493}
}

@article{Fei26,
  author       = {Uriel Feige},
  title        = {On best of both worlds allocations with subadditive valuations},
  journal      = {CoRR},
  volume       = {abs/2609.33588},
  year         = {2026},
  doi          = {10.48550/ARXIV.2609.33588}
}

@inproceedings{FFGL13,
  author       = {Michal Feldman and
                  Hu Fu and
                  Nick Gravin and
                  Brendan Lucier},
  title        = {Simultaneous auctions are (almost) efficient},
  booktitle    = {{STOC}},
  pages        = {201--210},
  publisher    = {{ACM}},
  year         = {2013},
  doi          = {10.1145/2488608.2488634}
}

@inproceedings{FG25,
  author       = {Uriel Feige and
                  Vadim Grinberg},
  title        = {Fair allocations with subadditive and {XOS} valuations},
  booktitle    = {{EC}},
  pages        = {160--185},
  publisher    = {{ACM}},
  year         = {2025},
  doi          = {10.1145/3736252.3742514}
}

@article{FG26b,
  author       = {Uriel Feige and
                  Vadim Grinberg},
  title        = {Approximate {MMS} allocations for large number of agents},
  journal      = {CoRR},
  volume       = {abs/2611.33051},
  year         = {2026},
  doi          = {10.48550/ARXIV.2611.33051}
}

@article{FH25,
  author       = {Uriel Feige and
                  Shengyu Huang},
  title        = {Concentration and maximin fair allocations for subadditive valuations},
  journal      = {CoRR},
  volume       = {abs/2502.13541},
  year         = {2025},
  doi          = {10.48550/ARXIV.2502.13541}
}

@article{GHSSY22,
  author       = {Mohammad Ghodsi and
                  Mohammad Taghi Hajiaghayi and
                  Masoud Seddighin and
                  Saeed Seddighin and
                  Hadi Yami},
  title        = {Fair allocation of indivisible goods: Beyond additive valuations},
  journal      = {Artif. Intell.},
  volume       = {303},
  pages        = {103633},
  year         = {2022},
  doi          = {10.1016/J.ARTINT.2021.103633}
}

@article{HZ25,
  author       = {Xin Huang and
                  Shengwei Zhou},
  title        = {A Strongly Polynomial-Time 7/9-Approximation Algorithm for Maximin Share Allocations},
  journal      = {CoRR},
  volume       = {abs/2511.13056},
  year         = {2025},
  doi          = {10.48550/ARXIV.2511.13056}
}

@inproceedings{KKM23,
  author       = {Pooja Kulkarni and
                  Rucha Kulkarni and
                  Ruta Mehta},
  title        = {Maximin Share Allocations for Assignment Valuations},
  booktitle    = {{AAMAS}},
  pages        = {2875--2876},
  publisher    = {{ACM}},
  year         = {2023}
}

@article{LLT26,
  author       = {Zehan Lin and
                  Shengxin Liu and
                  Biaoshuai Tao and
                  Xiaowei Wu and
                  Yuhao Zhang},
  title        = {{$(1-\varepsilon)$}-{MMS} Allocations},
  journal      = {CoRR},
  volume       = {abs/2611.33052},
  year         = {2026},
  doi          = {10.48550/ARXIV.2611.33052}
}

@article{LS26,
  author       = {Bo Li and
                  Ankang Sun},
  title        = {Toward Constant-Factor Maximin Share Guarantees for Subadditive Valuations},
  journal      = {CoRR},
  volume       = {abs/2611.05073},
  year         = {2026},
  doi          = {10.48550/ARXIV.2611.05073}
}

@article{MNP26,
  author       = {Calum MacRury and
                  Rian Neogi and
                  Kanstantsin Pashkovich and
                  Sahil Singla and
                  Siddharth M. Sundaram and
                  Chaitanya Swamy},
  title        = {Efficient Algorithms for Online Subadditive Combinatorial Allocations},
  journal      = {CoRR},
  volume       = {abs/2610.09050},
  year         = {2026},
  doi          = {10.48550/ARXIV.2610.09050}
}

@inproceedings{NPS24,
  author       = {Rian Neogi and
                  Kanstantsin Pashkovich and
                  Chaitanya Swamy},
  title        = {Budget-Feasible Mechanism Design: Simpler, Better Mechanisms and General Payment Constraints},
  booktitle    = {{ITCS}},
  series       = {LIPIcs},
  volume       = {287},
  pages        = {84:1--84:22},
  publisher    = {Schloss Dagstuhl - Leibniz-Zentrum f{\"{u}}r Informatik},
  year         = {2024},
  doi          = {10.4230/LIPICS.ITCS.2024.84}
}

@inproceedings{NPS25,
  author       = {Rian Neogi and
                  Kanstantsin Pashkovich and
                  Chaitanya Swamy},
  title        = {An {$O(\log\log n)$}-approximate budget feasible mechanism for subadditive valuations},
  booktitle    = {{EC}},
  pages        = {599},
  publisher    = {{ACM}},
  year         = {2025},
  note         = {Full version: arXiv:2506.04665},
  doi          = {10.1145/3736252.3742601}
}

@article{SS24,
  author       = {Masoud Seddighin and
                  Saeed Seddighin},
  title        = {Improved maximin guarantees for subadditive and fractionally subadditive fair allocation problem},
  journal      = {Artif. Intell.},
  volume       = {327},
  pages        = {104049},
  year         = {2024},
  doi          = {10.1016/J.ARTINT.2023.104049}
}

@inproceedings{SS25,
  author       = {Masoud Seddighin and
                  Saeed Seddighin},
  title        = {Beating the Logarithmic Barrier for the Subadditive Maximin Share Problem},
  booktitle    = {{EC}},
  pages        = {764--782},
  publisher    = {{ACM}},
  year         = {2025},
  note         = {Full version: arXiv:2506.05613},
  doi          = {10.1145/3736252.3742621}
}

@article{vN28,
  author       = {John von Neumann},
  title        = {Zur {T}heorie der {G}esellschaftsspiele},
  journal      = {Math. Ann.},
  volume       = {100},
  pages        = {295--320},
  year         = {1928},
  doi          = {10.1007/BF01448847}
}

@article{vN37,
  author       = {John von Neumann},
  title        = {{\"U}ber ein {\"o}konomisches {G}leichungssystem und eine {V}erallgemeinerung des {B}rouwerschen {F}ixpunktsatzes},
  journal      = {Ergebnisse eines Mathematischen Kolloquiums},
  volume       = {8},
  pages        = {73--83},
  year         = {1937}
}

\appendix
\section{Guiding graph proof of Lemma~\ref{lem:aux}}
\label{sec:guiding}

Here we sketch an alternative proof of Lemma~\ref{lem:aux}, based on the guiding graph approach.

\begin{proof}
Construct a huge bipartite graph $G$ with huge girth. One side is referred to as the allocation side. Its vertices correspond to pseudo-allocations (each agent gets a bundle, but bundles might overlap, and not all items need to be allocated). The other side is referred to as the agent side, and is partitioned into $n$ groups, one for each agent. Within group $i$, each vertex corresponds to a bundle, selected at random from the distribution $D'_i$ of the $b'_i$-APS fractional partition of agent $i$. A pseudo-allocation vertex corresponds to the pseudo-allocation induced by the bundles of its neighboring vertices on the agent side. Each vertex in group $i$ has degree $k_i$ (connected to $k_i$ pseudo-allocations). Each allocation vertex has degree $n$, connected to one vertex in each group. Thus, the number of vertices in group $i$ is a $1/k_i$ fraction of the number of vertices in the allocation side. If $G$ is sufficiently large, in each group $i$, the fraction of vertices associated with a particular APS bundle essentially equals its probability under $D'_i$.

As in~\cite{Fei09} and~\cite{SS25}, each item $e$ breaks $G$ into connected components, and if the girth is sufficiently large, practically all of them are trees. This last fact is proved by a branching process. As the girth is huge, locally each part of $G$ is a tree. Start at an allocation vertex, and orient all edges away from it. The expected number of distance 2 allocation vertices that contain $e$ can be computed as follows. Going through agent $i$, the agent vertex contains $e$ with probability $b'_i$, and if so, it generates $k_i - 1$ neighbors at distance~2 that contain $e$. Thus, the expectation is $\sum_i b'_i(k_i - 1) \le \sum_i b_i = 1$. If the expectation is strictly smaller than~1, the branching process dies, so with sufficiently large girth the component is a tree. If the expectation is exactly~1, the branching process still dies, because for every $\ell \ge 1$, going from a vertex $w$ at level $2\ell$ to its descendants in level $2\ell + 2$, the expectation is strictly smaller than~1 (because we omit the ancestor of $w$ at level $2\ell - 2$).

Within a tree connected component of an item $e$, pick an agent vertex as the root and orient edges away from it. In an allocation vertex $w$ in which $e$ is allocated, the agent that gets item $e$ is the one who holds the parent of $w$ in the respective tree for $e$.

For every agent vertex $w$ of group $i$, agent $i$ gets at least $\frac{1}{2}$-APS($b'_i$) in at least $k_i -1$ of the allocations connected to $w$. This is because in the union of any two of these allocations, the agent $i$ gets all items of $w$. (Technically, this holds only if for every item $e$ in the bundle of $w$ the respective connected component is a tree. This holds for almost all vertices $w$. The few vertices on which this does not hold can be compensated for by slackness in the analysis, due to the fact that in allocation vertices that serve as roots of trees, we can give $\frac{1}{2}$-APS to an additional agent of our choice. {Details} omitted.)

A pseudo-allocation in the graph $G$ partitions the set of agents into a set $S$ of satisfied agents (that get at least $\frac{1}{2}$-APS($b'_i$)) and the set $R$ of remaining agents.  We choose an allocation vertex $w$ at random. For every agent $i$, the probability of getting $\frac{1}{2}$-APS($b'_i$) is at least $1 - \frac{1}{k_i}$, as desired.
\end{proof}

\section{\texorpdfstring{$\frac{1}{8}$}{1/8}-MMS allocations: proof of Lemma~\ref{lem:MMS}}\label{app:mms}

In this section the agents have equal entitlements. We prove Lemma~\ref{lem:MMS}, and the ex-post guarantees of Corollary~\ref{cor:MMS}. The ex-ante guarantees are proved in Section~\ref{app:exante}.

Under the hypothesis of Lemma~\ref{lem:MMS}, the argument that gives Corollary~\ref{cor:APS} gives $\frac{1}{3q}$-MMS allocations. In Section~\ref{sec:equal-reduction} we reduce the lemma to a statement about allocation instances of a restricted form, and in Section~\ref{sec:equal-proof} we prove this statement. In Section~\ref{sec:best} we show that the best possible fraction of the MMS is the reciprocal of an integer.

\subsection{Reduction to discrete instances}\label{sec:equal-reduction}

\begin{definition}\label{def:integer}
Let $s \ge 2$ be an integer. An allocation instance is \emph{$s$-discrete} if every agent $i$ has a subadditive valuation $v_i$ that satisfies the following three properties.
\begin{enumerate}
  \item $MMS(\items, v_i, n) = 1$.
  \item $v_i(e) = \frac{1}{s}$ for every item $e \in \items$.
  \item $v_i(S) \in \{0, \frac{1}{s}, \frac{2}{s}, \ldots, 1\}$ for every bundle $S$.
\end{enumerate}
\end{definition}

In an $s$-discrete instance, every agent $i$ and every bundle $S$ satisfy the following. If $S \neq \emptyset$ then $v_i(S) \ge \frac{1}{s}$, by monotonicity. If $v_i(S) > \frac{1}{s}$ then $v_i(S) \ge \frac{2}{s}$, as $v_i(S)$ is an integer multiple of $\frac{1}{s}$. By subadditivity, $v_i(S) \le \frac{|S|}{s}$, and hence every MMS bundle contains at least $s$ items.

\begin{theorem}\label{thm:reduction}
Let $s \ge 2$ be an integer, and let $\frac{1}{s} < \rho \le \frac{1}{s-1}$. The following three statements are equivalent.
\begin{enumerate}
  \item For agents with equal entitlements and subadditive valuations, every allocation instance has a $\rho$-MMS allocation.
  \item Every $s$-discrete instance has an allocation $A$ such that $v_i(A_i) \ge \frac{2}{s}$ for every agent $i$.
  \item For agents with equal entitlements and subadditive valuations, every allocation instance has a $\frac{1}{s-1}$-MMS allocation.
\end{enumerate}
\end{theorem}

Items~2 and~3 do not involve $\rho$, and the theorem may be applied with $\rho = \frac{1}{s-1}$. Hence items~2 and~3 are equivalent for every integer $s \ge 2$.

The rounding that we use in the proof of Theorem~\ref{thm:reduction} extends to every $\ell$ a rounding that was used in~\cite{CCMS25} for $\ell = 3$.

\begin{definition}\label{def:rounding}
Let $\ell \ge 2$ be an integer, and let $v$ be a subadditive valuation. The \emph{$\ell$-rounding} of $v$ is the function $h^{\ell}$ in which $h^{\ell}(\emptyset) = 0$, and
\begin{equation}\label{eq:normalized}
  h^{\ell}(S) = \min\Bigl[1, \; \frac{1 + \lfloor (\ell - 1) \cdot v(S) \rfloor}{\ell}\Bigr]
\end{equation}
for every nonempty bundle $S$.
\end{definition}

\begin{proposition}\label{pro:rounding}
Let $\ell \ge 2$ be an integer, let $v$ be a subadditive valuation, and let $h^{\ell}$ be the $\ell$-rounding of $v$ (Definition~\ref{def:rounding}). Then $h^{\ell}$ has the following three properties.
\begin{enumerate}[label=(\roman*)]
  \item The function $h^{\ell}$ is a subadditive valuation (in particular, it is normalized and monotone), and $h^{\ell}(S) \in \{0, \frac{1}{\ell}, \frac{2}{\ell}, \ldots, 1\}$ for every bundle $S$. If $v(e) < \frac{1}{\ell-1}$ for every item $e$, then $h^{\ell}(e) = \frac{1}{\ell}$ for every item $e$.
  \item For every bundle $S$ and every integer $2 \le j \le \ell$, we have $h^{\ell}(S) \ge \frac{j}{\ell}$ if and only if $v(S) \ge \frac{j-1}{\ell-1}$. In particular, $h^{\ell}(S) \ge \frac{2}{\ell}$ if and only if $v(S) \ge \frac{1}{\ell-1}$, and $h^{\ell}(S) = 1$ if and only if $v(S) \ge 1$.
  \item If $v(B_j) \ge 1$ for each of $r \ge 1$ disjoint bundles $B_1, \ldots, B_r$, then $MMS(\items, h^{\ell}, r) = 1$.
\end{enumerate}
\end{proposition}

\begin{proof}[Proof of Proposition~\ref{pro:rounding}]
We first prove property~(i). By~\eqref{eq:normalized}, the function $h^{\ell}$ is normalized and monotone, and its values are in $\{0, \frac{1}{\ell}, \frac{2}{\ell}, \ldots, 1\}$. We now show that $h^{\ell}(S \cup T) \le h^{\ell}(S) + h^{\ell}(T)$ for every two bundles $S$ and $T$. If one of them is empty, this holds with equality. Otherwise, let $x = (\ell - 1) \cdot v(S)$ and $y = (\ell - 1) \cdot v(T)$. By subadditivity of $v$, $(\ell - 1) \cdot v(S \cup T) \le x + y$. As $\lfloor x + y \rfloor \le \lfloor x \rfloor + \lfloor y \rfloor + 1$,
\[
  h^{\ell}(S \cup T) \le \min\Bigl[1, \; \frac{1 + \lfloor x \rfloor}{\ell} + \frac{1 + \lfloor y \rfloor}{\ell}\Bigr] \le \min\Bigl[1, \; \frac{1 + \lfloor x \rfloor}{\ell}\Bigr] + \min\Bigl[1, \; \frac{1 + \lfloor y \rfloor}{\ell}\Bigr] = h^{\ell}(S) + h^{\ell}(T) .
\]
Finally, if $v(e) < \frac{1}{\ell-1}$ then $(\ell - 1) \cdot v(e) < 1$, and so $h^{\ell}(e) = \min[1, \frac{1}{\ell}] = \frac{1}{\ell}$.

We now prove property~(ii). Let $2 \le j \le \ell$ be an integer. For the empty bundle, $h^{\ell}(\emptyset) = 0 < \frac{j}{\ell}$ and $v(\emptyset) = 0 < \frac{j-1}{\ell-1}$. Let $S$ be a nonempty bundle. As $j \le \ell$, we have $h^{\ell}(S) \ge \frac{j}{\ell}$ if and only if $\lfloor (\ell - 1) \cdot v(S) \rfloor \ge j - 1$. As $j - 1$ is an integer, this is the case if and only if $(\ell - 1) \cdot v(S) \ge j - 1$, namely, if and only if $v(S) \ge \frac{j-1}{\ell-1}$. The two additional claims of property~(ii) are the cases $j = 2$ and $j = \ell$, as $h^{\ell}(S) \le 1$.

It remains to prove property~(iii). Let $B_1, \ldots, B_r$ be disjoint bundles with $v(B_j) \ge 1$ for every $j$. Adding to $B_1$ the items that are in none of these bundles gives a partition of $\items$ into $r$ bundles. By property~(ii) and by monotonicity of $h^{\ell}$, each of these $r$ bundles has $h^{\ell}$ value~1. As $h^{\ell}(S) \le 1$ for every bundle $S$, it follows that $MMS(\items, h^{\ell}, r) = 1$.
\end{proof}

In the proof of Theorem~\ref{thm:reduction}, we apply Proposition~\ref{pro:rounding} with $\ell = s$ to the valuation $v_i$ of an agent $i$, scaled so that her MMS is~1.

\begin{proof}[Proof of Theorem~\ref{thm:reduction}]
Item~1 implies item~2, because an $s$-discrete instance is an allocation instance with equal entitlements and subadditive valuations in which the MMS of every agent is~1. Hence a $\rho$-MMS allocation $A$ of it satisfies $v_i(A_i) \ge \rho > \frac{1}{s}$ for every agent $i$, and as $v_i(A_i)$ is an integer multiple of $\frac{1}{s}$, it is at least $\frac{2}{s}$. Item~3 implies item~1 because $\rho \le \frac{1}{s-1}$.

It remains to show that item~2 implies item~3. Suppose that item~2 holds, and consider an allocation instance with $n$ agents with equal entitlements and subadditive valuations. We may assume without loss of generality that $MMS(\items, v_i, n) = 1$ and $v_i(e) < \frac{1}{s-1}$ for every agent $i$ and every item $e$. This follows by scaling the valuations, and by Lemma~\ref{lem:remove}: an item $e$ with $v_i(e) \ge \frac{1}{s-1} \cdot MMS(\items, v_i, n)$ can be given to agent $i$, and both of them removed.

For every agent $i$, let $h_i^s$ denote the $s$-rounding of $v_i$ (Definition~\ref{def:rounding} with $\ell = s$). We show that the agents, the items and the valuations $h_i^s$ form an $s$-discrete instance. Fix an agent $i$. By property~(i) of Proposition~\ref{pro:rounding} (with $\ell = s$), $h_i^s$ is a subadditive valuation with values in $\{0, \frac{1}{s}, \frac{2}{s}, \ldots, 1\}$, and $h_i^s(e) = \frac{1}{s}$ for every item $e$. As $MMS(\items, v_i, n) = 1$, there is a partition of $\items$ into bundles $B_1, \ldots, B_n$ with $v_i(B_j) \ge 1$ for every $j$, and hence $MMS(\items, h_i^s, n) = 1$, by property~(iii).

As item~2 holds, there is an allocation $A$ with $h_i^s(A_i) \ge \frac{2}{s}$ for every agent $i$, and hence $v_i(A_i) \ge \frac{1}{s-1}$, by property~(ii).
\end{proof}

\subsection{Proofs of Lemma~\ref{lem:MMS} and of Corollary~\ref{cor:MMS}}\label{sec:equal-proof}

By Theorem~\ref{thm:reduction} (the equivalence of items~2 and~3), in order to prove Lemma~\ref{lem:MMS} it suffices to prove the following lemma for $s = 3q$.

\begin{lemma}\label{lem:general-discrete}
Let $q \ge 3$ and $s$ be integers with $s - 1 > \frac{5q}{2}$, and suppose that for agents with equal entitlements and subadditive valuations, every allocation instance has a $\frac{1}{q}$-MMS $2$-multi-allocation. Then every $s$-discrete instance has an allocation $A$ such that $v_i(A_i) \ge \frac{2}{s}$ for every agent $i$.
\end{lemma}

In the rest of this section, up to the proof of Lemma~\ref{lem:MMS}, $q$ and $s$ are as in Lemma~\ref{lem:general-discrete}, and the hypothesis of the lemma holds. Applying this hypothesis directly to an $s$-discrete instance does not suffice. For $s = 3q$ it gives $v_i(A_i) \ge \frac{1}{q} = \frac{3}{s}$, and then Lemma~\ref{lem:halving} only guarantees that $v_i(A'_i) \ge \frac{1}{2} \cdot (\frac{3}{s} - \frac{1}{s}) = \frac{1}{s}$. The loss is due to the term $\max_{e \in A_i} v_i(e) = \frac{1}{s}$. We therefore apply the hypothesis to other valuations, in which the MMS is still~1, but single items have a smaller value. We first do so under the assumption that pairs of items have small value (Proposition~\ref{pro:cheap-pairs}), and then we remove this assumption.

\begin{definition}\label{def:robust-instance}
A nonempty bundle $B$ is \emph{robust} for agent $i$ if $v_i(B \setminus \{e\}) \ge \frac{s-1}{s}$ for every item $e \in B$. An allocation instance with $n$ agents, with equal entitlements and subadditive valuations, is \emph{robust} if every agent $i$ satisfies the following three properties.
\begin{enumerate}
  \item $v_i(e) = \frac{1}{s}$ for every item $e \in \items$.
  \item $v_i(S) \in \{0, \frac{1}{s}, \frac{2}{s}, \ldots, 1\}$ for every bundle $S$.
  \item There is a partition of $\items$ into $n$ bundles that are robust for agent $i$.
\end{enumerate}
\end{definition}

If $B$ is robust for agent $i$, then $v_i(B) \ge \frac{s-1}{s}$ by monotonicity, and so $v_i(B \setminus \{e\}) \ge \frac{s-1}{s}$ holds also for items $e \not\in B$.

Every $s$-discrete instance is robust. Properties~1 and~2 hold by definition. For property~3, take an MMS partition of agent $i$. Each of its bundles $B$ satisfies $v_i(B) = 1$, and hence $B \ne \emptyset$ and $v_i(B \setminus \{e\}) \ge v_i(B) - v_i(e) = \frac{s-1}{s}$ for every item $e \in B$.

\subsubsection*{Instances in which pairs of items have small value}

Here we consider robust instances that satisfy the following assumption.

\begin{assumption}\label{as:pairs}
For every agent $i$ and every two items $e, e' \in \items$, we have $v_i(\{e, e'\}) = \frac{1}{s}$.
\end{assumption}

\begin{definition}\label{def:modified}
For an agent $i$ in a robust instance, the \emph{modified valuation} $v'_i$ is the function in which $v'_i(\emptyset) = 0$, and
\[
  v'_i(S) = \min\biggl[ 1, \; \frac{s}{s-1} \cdot v_i(S), \; \min_{e \in S} \Bigl[ \frac{s}{s-1} \cdot v_i(S \setminus \{e\}) + \frac{1}{2(s-1)} \Bigr] \biggr]
\]
for every nonempty bundle $S$.
\end{definition}

For every item $e$, we have $v'_i(e) = \min[1, \frac{1}{s-1}, \frac{1}{2(s-1)}] = \frac{1}{2(s-1)}$. For every bundle $S$, we have $v'_i(S) \le \frac{s}{s-1} \cdot v_i(S)$, and
\begin{equation}\label{eq:modified-item}
  v'_i(S) \le \frac{s}{s-1} \cdot v_i(S \setminus \{e\}) + \frac{1}{2(s-1)} \quad \text{for every item $e \in \items$,}
\end{equation}
where for $e \not\in S$ this holds because $S \setminus \{e\} = S$.

\begin{claim}\label{cl:modified-mms}
In a robust instance, $MMS(\items, v'_i, n) = 1$ for every agent $i$.
\end{claim}

\begin{proof}
If $B$ is robust for agent $i$, then $\frac{s}{s-1} \cdot v_i(B) \ge 1$ and $\frac{s}{s-1} \cdot v_i(B \setminus \{e\}) \ge 1$ for every item $e \in B$, and so $v'_i(B) = 1$. By property~3 of Definition~\ref{def:robust-instance}, there is a partition of $\items$ into $n$ such bundles. As $v'_i(S) \le 1$ for every bundle $S$, the claim follows.
\end{proof}

\begin{claim}\label{cl:modified-subadditive}
In a robust instance that satisfies Assumption~\ref{as:pairs}, $v'_i$ is a subadditive valuation for every agent $i$.
\end{claim}

\begin{proof}
By definition, $v'_i(\emptyset) = 0$. Let $A$ and $B$ be bundles.

We first prove that if $A \subseteq B$ then $v'_i(A) \le v'_i(B)$. If $v'_i(B) = 1$, this holds because $v'_i(A) \le 1$. If $v'_i(B) = \frac{s}{s-1} \cdot v_i(B)$, then $v'_i(A) \le \frac{s}{s-1} \cdot v_i(A) \le v'_i(B)$. Otherwise, $v'_i(B) = \frac{s}{s-1} \cdot v_i(B \setminus \{e\}) + \frac{1}{2(s-1)}$ for some item $e \in B$, and by~\eqref{eq:modified-item},
\[
  v'_i(A) \le \frac{s}{s-1} \cdot v_i(A \setminus \{e\}) + \frac{1}{2(s-1)} \le v'_i(B) .
\]

We now prove that $v'_i(A \cup B) \le v'_i(A) + v'_i(B)$. If $v'_i(A) = 1$ or $v'_i(B) = 1$, this holds because $v'_i(A \cup B) \le 1$. Otherwise, up to exchanging $A$ and $B$, one of the following cases holds.

{\em Case 1: $v'_i(A) = \frac{s}{s-1} \cdot v_i(A)$ and $v'_i(B) = \frac{s}{s-1} \cdot v_i(B)$.} By subadditivity of $v_i$, $v'_i(A \cup B) \le \frac{s}{s-1} \cdot v_i(A \cup B) \le v'_i(A) + v'_i(B)$.

{\em Case 2: $v'_i(A) = \frac{s}{s-1} \cdot v_i(A \setminus \{e\}) + \frac{1}{2(s-1)}$ for an item $e \in A$, and $v'_i(B) = \frac{s}{s-1} \cdot v_i(B)$.} As $(A \cup B) \setminus \{e\} \subseteq (A \setminus \{e\}) \cup B$, \eqref{eq:modified-item} and subadditivity of $v_i$ give
\[
  v'_i(A \cup B) \le \frac{s}{s-1} \cdot \bigl( v_i(A \setminus \{e\}) + v_i(B) \bigr) + \frac{1}{2(s-1)} = v'_i(A) + v'_i(B) .
\]

{\em Case 3: $v'_i(A) = \frac{s}{s-1} \cdot v_i(A \setminus \{e\}) + \frac{1}{2(s-1)}$ for an item $e \in A$, and $v'_i(B) = \frac{s}{s-1} \cdot v_i(B \setminus \{e'\}) + \frac{1}{2(s-1)}$ for an item $e' \in B$.} If $e = e'$, then $(A \cup B) \setminus \{e\} = (A \setminus \{e\}) \cup (B \setminus \{e'\})$, and as in Case~2,
\[
  v'_i(A \cup B) \le \frac{s}{s-1} \cdot \bigl( v_i(A \setminus \{e\}) + v_i(B \setminus \{e'\}) \bigr) + \frac{1}{2(s-1)} \le v'_i(A) + v'_i(B) .
\]
If $e \ne e'$, then $v_i(\{e, e'\}) = \frac{1}{s}$ by Assumption~\ref{as:pairs}, and subadditivity of $v_i$ gives
\[
  v'_i(A \cup B) \le \frac{s}{s-1} \cdot \bigl( v_i(A \setminus \{e\}) + v_i(B \setminus \{e'\}) + v_i(\{e, e'\}) \bigr) = v'_i(A) + v'_i(B) ,
\]
where the equality holds because $\frac{s}{s-1} \cdot \frac{1}{s} = \frac{1}{s-1} = 2 \cdot \frac{1}{2(s-1)}$.
\end{proof}

\begin{proposition}\label{pro:cheap-pairs}
Every robust instance that satisfies Assumption~\ref{as:pairs} has an allocation $A$ such that $v_i(A_i) \ge \frac{2}{s}$ for every agent $i$.
\end{proposition}

\begin{proof}
By Claims~\ref{cl:modified-mms} and~\ref{cl:modified-subadditive}, the valuations $v'_i$ are subadditive, and $MMS(\items, v'_i, n) = 1$ for every agent $i$. Hence by the hypothesis of Lemma~\ref{lem:general-discrete}, there is a $2$-multi-allocation $A_1, \ldots, A_n$ with $v'_i(A_i) \ge \frac{1}{q}$ for every agent $i$. By Lemma~\ref{lem:halving}, there are disjoint sets $A'_i \subseteq A_i$ with
\[
  \frac{s}{s-1} \cdot v_i(A'_i) \ge v'_i(A'_i) \ge \frac{1}{2} \cdot \Bigl(v'_i(A_i) - \max_{e \in A_i} v'_i(e)\Bigr) \ge \frac{1}{2} \cdot \Bigl(\frac{1}{q} - \frac{1}{2(s-1)}\Bigr) > \frac{1}{s-1} ,
\]
where the last inequality is equivalent to $s - 1 > \frac{5q}{2}$. Hence $v_i(A'_i) > \frac{1}{s}$, and as $v_i(A'_i)$ is an integer multiple of $\frac{1}{s}$, $v_i(A'_i) \ge \frac{2}{s}$. Allocating the remaining items arbitrarily gives an allocation as desired, by monotonicity.
\end{proof}

\subsubsection*{Removing the assumption}

If Assumption~\ref{as:pairs} does not hold, then $v_i(\{e, e'\}) \ge \frac{2}{s}$ for some agent $i$ and two items $e$ and $e'$, and the bundle $\{e, e'\}$ suffices for agent $i$. The following claim shows that we may give her this bundle and continue with the other agents.

\begin{claim}\label{cl:pair-removal}
If an agent and two items are removed from a robust instance with $n \ge 2$ agents, then the resulting instance is robust.
\end{claim}

\begin{proof}
Let $e_1$ and $e_2$ be the removed items. Properties~1 and~2 of Definition~\ref{def:robust-instance} are preserved. For property~3, fix a remaining agent $i$, and let $P_1, \ldots, P_n$ be a partition of $\items$ into bundles that are robust for her. We show that there is a partition of $\items \setminus \{e_1, e_2\}$ into $n - 1$ bundles that are robust for her.

Suppose first that $e_1$ and $e_2$ are in the same bundle, and without loss of generality, let this bundle be $P_n$. Add the items of $P_n \setminus \{e_1, e_2\}$ to $P_1$. The resulting bundle $S = P_1 \cup (P_n \setminus \{e_1, e_2\})$ is robust, because $v_i(S \setminus \{e\}) \ge v_i(P_1 \setminus \{e\}) \ge \frac{s-1}{s}$ for every item $e \in S$. The partition is $S, P_2, \ldots, P_{n-1}$.

It remains to consider the case that $e_1$ and $e_2$ are in different bundles, and without loss of generality, $e_1 \in P_1$ and $e_2 \in P_2$. Let $S = (P_1 \setminus \{e_1\}) \cup (P_2 \setminus \{e_2\})$. As $P_1$ and $P_2$ are disjoint, every item $e \in S$ is in only one of them, and so
\[
  v_i(S \setminus \{e\}) \ge \min[v_i(P_1 \setminus \{e_1\}), v_i(P_2 \setminus \{e_2\})] \ge \frac{s-1}{s} .
\]
Moreover, $S$ is nonempty, as $v_i(P_1 \setminus \{e_1\}) > 0$. Hence $S$ is robust, and the partition is $S, P_3, \ldots, P_n$.
\end{proof}

\begin{proof}[Proof of Lemma~\ref{lem:general-discrete}]
Consider an $s$-discrete instance. As shown above, it is robust. As long as there are an agent $i$ and two items $e$ and $e'$ that were not yet removed, with $v_i(\{e, e'\}) \ge \frac{2}{s}$, agent $i$ is given $\{e, e'\}$, and $i$, $e$ and $e'$ are removed. If no agent remains, the remaining items are allocated arbitrarily and we are done. Otherwise, the remaining instance is robust, by Claim~\ref{cl:pair-removal}. In it, every two items $e$ and $e'$ and every agent $i$ satisfy $\frac{1}{s} = v_i(e) \le v_i(\{e, e'\}) < \frac{2}{s}$, and hence $v_i(\{e, e'\}) = \frac{1}{s}$. Thus Assumption~\ref{as:pairs} holds, and Proposition~\ref{pro:cheap-pairs} gives every remaining agent $i$ a bundle of $v_i$ value at least $\frac{2}{s}$.
\end{proof}

\begin{proof}[Proof of Lemma~\ref{lem:MMS}]
By Lemma~\ref{lem:general-discrete} and Theorem~\ref{thm:reduction}, $\frac{1}{s-1}$-MMS allocations exist for every integer $s$ with $s - 1 > \frac{5q}{2}$. This holds for $s = 3q$, because $3q - 1 > \frac{5q}{2}$ for $q \ge 3$.
\end{proof}

The smallest integer $s - 1$ that satisfies $s - 1 > \frac{5q}{2}$ is $\lfloor \frac{5q}{2} \rfloor + 1$. It equals $3q - 1$ for $q \in \{3, 4\}$, and it is smaller than $3q - 1$ for every $q \ge 5$.

\begin{proof}[Proof of the ex-post guarantees of Corollary~\ref{cor:MMS}]
Consider an allocation instance with equal entitlements and subadditive valuations. By Theorem~\ref{thm:main}, it has a $\frac{1}{3}$-APS $2$-multi-allocation. This is a $\frac{1}{3}$-MMS $2$-multi-allocation, because $APS(\items, v_i, \frac{1}{n}) \ge MMS(\items, v_i, n)$ for every agent $i$. Hence the hypothesis of Lemma~\ref{lem:MMS} holds with $q = 3$, and by this lemma, every such instance has a $\frac{1}{3 \cdot 3 - 1}$-MMS allocation, namely, a $\frac{1}{8}$-MMS allocation.
\end{proof}

\subsection{The best possible fraction}\label{sec:best}

Here we show that the best possible fraction of the MMS is $\frac{1}{k}$ for an integer $2 \le k \le 8$, and we characterize $k$ by means of $s$-discrete instances. This follows from Theorem~\ref{thm:reduction} and Corollary~\ref{cor:MMS}.

\begin{corollary}\label{cor:reciprocal}
There is an integer $k$, with $2 \le k \le 8$, for which the following two statements hold.
\begin{enumerate}
  \item For agents with equal entitlements and subadditive valuations, every allocation instance has a $\frac{1}{k}$-MMS allocation.
  \item For every integer $s \ge 2$, we have $s \le k$ if and only if there is an $s$-discrete instance in which every allocation $A$ satisfies $\min_{i \in \agents} v_i(A_i) \le \frac{1}{s}$.
\end{enumerate}
\end{corollary}

With $s = k$, item~2 gives a $k$-discrete instance in which $\min_{i \in \agents} v_i(A_i) \le \frac{1}{k}$ for every allocation $A$. As the MMS of every agent in this instance is~1, it has no $\rho$-MMS allocation for $\rho > \frac{1}{k}$. Hence $\frac{1}{k}$ is the largest value of $\rho$ for which every allocation instance with equal entitlements and subadditive valuations has a $\rho$-MMS allocation. Corollary~\ref{cor:reciprocal} does not determine the value of $k$.

\begin{proof}
Let $K$ denote the set of positive integers $t$ for which every allocation instance with equal entitlements and subadditive valuations has a $\frac{1}{t}$-MMS allocation. By Corollary~\ref{cor:MMS} we have $8 \in K$. Let $k = \min K$. Then $k \le 8$, and item~1 holds because $k \in K$. Consider two agents and four items arranged in a $2$ by $2$ matrix, where for every nonempty bundle $S$, $v_1(S) = 1$ if $S$ contains a row and $v_1(S) = \frac{1}{2}$ otherwise, and $v_2(S) = 1$ if $S$ contains a column and $v_2(S) = \frac{1}{2}$ otherwise. These valuations are subadditive, as every nonempty bundle has value $\frac{1}{2}$ or~1, and the MMS of each agent is~1. As every row intersects every column, every allocation $(A_1, A_2)$ satisfies $\min[v_1(A_1), v_2(A_2)] \le \frac{1}{2}$, and so this instance has no $1$-MMS allocation. Hence $1 \not\in K$, and so $k \ge 2$.

Let $t$ be a positive integer. If $t \ge k$ then $t \in K$, because every $\frac{1}{k}$-MMS allocation is a $\frac{1}{t}$-MMS allocation, and if $t < k$ then $t \not\in K$, by the choice of $k$. Thus $t \in K$ if and only if $t \ge k$.

We now prove item~2. Let $s \ge 2$ be an integer. As noted after Theorem~\ref{thm:reduction}, its items~2 and~3 are equivalent. Item~3 is the statement that $s - 1 \in K$, and by the previous paragraph (with $t = s - 1$), it holds if and only if $s - 1 \ge k$. Hence every $s$-discrete instance has an allocation $A$ such that $v_i(A_i) \ge \frac{2}{s}$ for every agent $i$ if and only if $s - 1 \ge k$. In an $s$-discrete instance, $v_i(A_i) < \frac{2}{s}$ if and only if $v_i(A_i) \le \frac{1}{s}$. It follows that there is an $s$-discrete instance in which every allocation $A$ satisfies $\min_{i \in \agents} v_i(A_i) \le \frac{1}{s}$ if and only if $s - 1 < k$, namely, if and only if $s \le k$.
\end{proof}

\section{Ex-ante guarantees}\label{app:exante}

The ex-ante guarantees of Corollaries~\ref{cor:APS} and~\ref{cor:MMS} follow from the ex-post guarantees by the following proposition. A randomized allocation is $\rho$-APS ex-post if every allocation in its support is $\rho$-APS, and likewise for the MMS.

\begin{proposition}\label{pro:exante}
Let $0 < \rho \le 1$, and let $\eta = \min[\frac{\rho}{2 + \rho}, \frac{1}{4}]$. Consider agents with equal entitlements and subadditive valuations.
\begin{enumerate}
  \item If every allocation instance has a $\rho$-MMS allocation, then every allocation instance has a randomized allocation that is $\rho$-MMS ex-post and $\eta$-MES ex-ante.
  \item If every allocation instance has a $\rho$-APS allocation, then every allocation instance has a randomized allocation that is $\rho$-APS ex-post and $\eta$-MES ex-ante.
\end{enumerate}
\end{proposition}

\begin{proof}
Item~1 is Theorem~4 of~\cite{Fei26}. For item~2, use the randomized allocation of~\cite{Fei26} with $\rho \cdot APS(\items, v_i, \frac{1}{n})$ in place of $\rho \cdot MMS(\items, v_i, n)$ in the threshold for taking an item, and with a $\rho$-APS allocation (which exists by hypothesis) in place of a $\rho$-MMS allocation of the set $\items'$ of items not taken to the $n'$ agents that took no item. By Lemma~\ref{lem:remove}, $APS(\items', v_i, \frac{1}{n'}) \ge APS(\items, v_i, \frac{1}{n})$ for each of these agents, so the allocation is $\rho$-APS ex-post. This implies the ex-ante guarantee of agent $i$ unless $\rho \cdot APS(\items, v_i, \frac{1}{n}) < \eta \cdot MES(\items, v_i, n)$. In that case also $\rho \cdot MMS(\items, v_i, n) < \eta \cdot MES(\items, v_i, n)$, so her threshold is $\eta \cdot MES(\items, v_i, n)$, as in~\cite{Fei26}. Claim~14 of~\cite{Fei26} then gives her expected value at least $\eta \cdot MES(\items, v_i, n)$: its proof holds whenever every other agent takes at most one item and then leaves, and agent $i$, if she takes no item, gets at least $\rho \cdot MMS(\items', v_i, n')$, which holds here because $APS(\items', v_i, \frac{1}{n'}) \ge MMS(\items', v_i, n')$.
\end{proof}

\begin{proof}[Proof of the ex-ante guarantees of Corollaries~\ref{cor:APS} and~\ref{cor:MMS}]
By Section~\ref{sec:equal}, $\frac{1}{9}$-APS allocations exist. Hence item~2 of Proposition~\ref{pro:exante} applies with $\rho = \frac{1}{9}$, and then $\eta = \frac{\rho}{2 + \rho} = \frac{1}{19}$. By Section~\ref{sec:equal-proof}, $\frac{1}{8}$-MMS allocations exist. Hence item~1 of Proposition~\ref{pro:exante} applies with $\rho = \frac{1}{8}$, and then $\eta = \frac{\rho}{2 + \rho} = \frac{1}{17}$.
\end{proof}

\end{document}